\documentclass[aps,twocolumn]{revtex4}
\usepackage{hyperref}
\usepackage[sort&compress]{natbib}
\usepackage{amsfonts}
\usepackage{amsmath}
\usepackage{amssymb,epsf}
\usepackage{latexsym}
\usepackage{graphicx,epsfig}
\usepackage{epstopdf}
\usepackage{caption}

\graphicspath{{./figs/}}

\begin{document}

\title{Generalized Ghost Dark Energy in Kaniadakis Cosmology}

\author{A. Sheykhi,\footnote{asheykhi@shirazu.ac.ir} A. Dezhakam, A. Dehyadegari,\footnote{amin.dehyadegari@shirazu.ac.ir} E.
Ebrahimi\footnote{es.ebrahimi@shirazu.ac.ir}}

\address{Department of Physics, College of
Science, Shiraz University, Shiraz 71454, Iran\\
Biruni Observatory, College of Science, Shiraz University, Shiraz
71454, Iran}

\begin{abstract}
We study the cosmological implications of the generalized ghost
dark energy (GGDE) model in the framework of Kaniadakis cosmology.
Starting from the Kaniadakis entropy and employing the
gravity-thermodynamics conjecture at the apparent horizon of a
spatially flat Friedmann-Robertson-Walker universe, we derive the
modified Friedmann equations. We then consider a generalized ghost
dark energy component whose energy density includes both the
linear Hubble term and a term proportional to $H^2$, allowing for
a possible interaction with pressureless matter. We obtain the
evolution equations for the dark energy density parameter, the
equation-of-state parameter, and the deceleration parameter, and
solve them numerically for small deviations from the standard
entropy and GDE model. We find that the universe undergoes a
transition from decelerated to accelerated expansion at $z_t\simeq
0.4$--$0.6$ and approaches a de Sitter-like phase in the far
future. Introducing interaction between dark sector components
allows the dark energy equation-of-state parameter to cross the
phantom divide. Using the squared sound speed $v_s^2$, we show
that the GGDE model is classically unstable against adiabatic
perturbations, with $v_s^2$ remaining negative throughout the
redshift range considered. We emphasize that this instability is a
characteristic feature of the GDE model itself and is not induced
by the Kaniadakis entropy. Finally, we perform a statefinder
diagnostic and show that the model deviates from the $\Lambda$CDM
scenario at the present epoch, with the deviation depending on the
Kaniadakis parameter, the interaction strength, and the GGDE
parameter.
\end{abstract}

\maketitle
\section{Introduction}\label{intro}
The discovery of the accelerated expansion of the universe, first
inferred from observations of type Ia supernovae
\cite{riess1998,perlmutter1999} and subsequently corroborated by
cosmic microwave background anisotropies \cite{spergel2003} and
large-scale structure surveys \cite{tegmark2004}, stands among the
most significant developments in modern cosmology. Explaining the
origin of this acceleration remains one of the central challenges
of theoretical physics. Within the framework of general
relativity, the acceleration is conventionally attributed to a
mysterious component with negative pressure, dubbed dark energy,
which constitutes roughly seventy percent of the present energy
budget of the universe. The simplest candidate is the cosmological
constant $\Lambda$, whose exceedingly small and finely tuned value
gives rise to the well-known cosmological constant problem
\cite{weinberg1989,peebles2003}. This drawback has motivated a
wide variety of alternative scenarios, including dynamical
scalar-field models such as quintessence
\cite{ratra1988,wetterich1988}, phantom fields
\cite{caldwell2002}, modified gravity theories \cite{nojiri2011},
and holographic dark energy \cite{mli2004,wang}.

Among the various proposals, holographic dark energy is
particularly appealing because it connects the dark energy density
to the fundamental holographic principle. A closely related and
physically well-motivated candidate is ghost dark energy (GDE),
which arises from the anomalous QCD vacuum energy in a fluctuating
background. According to this picture, the Veneziano ghost field,
which is a necessary ingredient for resolving the $U(1)_A$ problem
in QCD, produces a vacuum energy density proportional to the
Hubble parameter, $\rho_D \propto H$
\cite{urban2010a,urban2010b,cai2011notes,GDESh1,GDESh2,GDESh3}.
One should note that, in a flat background, the Veneziano ghost
field contribution to the energy density cancels, while it leaves
a finite impact in a nonflat background as well as a dynamical
spacetime \cite{urban2010a,urban2010b,cai2011notes}. It has been
shown that for GDE in both flat and nonflat universes, $v_s^2$ is
always negative, regardless of whether interactions between dark
matter and GDE are taken into account. This implies that the
perfect fluid description of GDE is classically unstable against
perturbations up to a semi-Newtoniatian approch
\cite{GDESh1,Biswas:2018voo,gul2025}.

Despite its nontrivial origin, the GDE model has been shown to be
compatible with current cosmological observations and provides a
natural explanation for the cosmic coincidence problem
\cite{Ebr,Kumar}. A further generalization, in which the dark
energy density receives an additional contribution proportional to
$H^2$, has been proposed as a phenomenological approach to the
cosmological constant problem \cite{cai2012more}. This generalized
ghost dark energy (GGDE) model interpolates between the pure GDE
scenario and the cosmological constant, and its cosmological
consequences, including the effects of interaction with dark
matter, have been explored in the literature
\cite{GDESh3,malekjani2013,Malek}.

On the other hand, the thermodynamic interpretation of gravity has
provided a powerful route for deriving the Friedmann equations and
for exploring possible modifications of general relativity. The
pioneering work of Jacobson \cite{jacobson1995}, followed by
Padmanabhan \cite{padmanabhan2005,padmanabhan2010} and others,
established that the Einstein field equations can be recast as a
thermodynamic identity at the horizon. In this framework, the
first law of thermodynamics applied to the apparent horizon of a
Friedmann-Robertson--Walker (FRW) universe, together with the
Bekenstein-Hawking entropy-area relation, reproduces the standard
Friedmann equations \cite{cai2005,wang2,Cai2}. Conversely, any
modification of the entropy-area law translates into a
modification of the Friedmann equations, thereby providing a
systematic way of constructing modified cosmological models.

Recently, considerable attention has been devoted to entropic
modifications inspired by generalized statistical mechanics. Among
these, the Kaniadakis entropy ($K$-entropy), which follows from a
relativistic deformation of the Boltzmann-Gibbs statistics
governed by a single parameter $K$, occupies a distinguished
position \cite{kaniadakis2002,kaniadakis2005}. The Kaniadakis
framework preserves the fundamental properties of standard
thermodynamics while incorporating relativistic corrections, and
it has been successfully applied to a wide range of physical
systems. In the cosmological context, replacing the
Bekenstein-Hawking entropy with its Kaniadakis counterpart and
invoking the gravity-thermodynamics conjecture leads to modified
Friedmann equations that contain correction terms of order $K^2$
\cite{sheykhi2024,lymperis2021,luciano2022,Shey2,dehyadegari2026modified}.
These corrections are expected to become significant only in the
early universe or in regimes where the horizon area is small,
while remaining negligible at late times. The cosmological
consequences of Kaniadakis entropy, including its implications for
the dark energy sector, have begun to be explored only recently.
In particular, the GDE model has been investigated within the
Kaniadakis framework, and its background dynamics, stability
properties, and geometrical diagnostics have been analyzed
\cite{dezhakam2026ghost}. Beside GGDE model is disclosed in other
modified gravity frameworks
\cite{gul2025,altaibayeva2026,fractal2024}. The relativistic
foundations of $K$-entropy recently explored by Kaniadakis
\cite{kaniadakis2024}. He demonstrated that $K$-entropy, together
with its classical Boltzmann-Gibbs-Shannon limit, follows uniquely
from five axioms: the three standard Khinchin-Shannon axioms
together with new self-duality and scaling axioms. He further
argued that the physical basis of the self-duality and scaling
axioms lies in the first principles of relativistic physics,
namely the Galilean relativity principle and Einstein's principle
of the constancy of the speed of light. This formalism unifies the
description of simple and complex systems, preserves the defining
features of classical statistical mechanics, and addresses
long-standing problems-such as how thermodynamic quantities like
temperature and entropy transform under a change of reference
frame \cite{kaniadakis2024}.

In this paper, we extend the analysis of
Ref.~\cite{dezhakam2026ghost} to the generalized ghost dark energy
scenario in the framework of Kaniadakis cosmology. Our aim is
twofold. First, we wish to determine how the additional term
$H^2$, together with the Kaniadakis corrections, affects the
background cosmological evolution, the equation-of-state
parameter, and the deceleration parameter. Second, and perhaps
more importantly, we address the stability of the model against
adiabatic perturbations by computing the squared sound speed
$v_s^2$.

The structure of the paper is as follows. In
Sec.~\ref{Kaniadakis}, we review the construction of the
cosmological framework based on Kaniadakis entropy and derive the
modified Friedmann equations by applying the first law of
thermodynamics at the apparent horizon. In
Sec.~\ref{GDEKaniadakis}, we introduce the generalized ghost dark
energy model in the Kaniadakis cosmology, obtain the evolution
equations for the density parameter, the equation-of-state
parameter, and the deceleration parameter, and discuss the
interacting scenario. In Sec.~\ref{Numerical}, we present a
detailed numerical analysis of the model, including the
cosmological evolution of the relevant parameters, the stability
analysis based on the squared sound speed, and the statefinder
diagnostic. Finally, Sec.~\ref{closing} is devoted to our closing
remarks.
\section{Kaniadakis cosmology}\label{Kaniadakis}
Our starting point is the development of a cosmological framework
based on Kaniadakis entropy. This is achieved by replacing the
standard Bekenstein-Hawking entropy with its Kaniadakis
counterpart and using the thermodynamics-gravity conjecture. After
enforcing the first law of thermodynamics at the apparent horizon
of a spatially flat FRW spacetime, we obtain the modified
Friedmann equations governing the cosmic expansion. A
detailed review of Kaniadakis entropy can be found in Refs. \cite%
{abreu2016,abreu2017,abreu2018,abreu2019}.

The metric of a spatially homogeneous and isotropic FRW universe with flat spatial geometry is written as
\begin{equation}
ds^{2}=-dt^{2}+a^{2}(t)dr^{2}+R^{2}(d\theta ^{2}+sin^{2}\theta d\phi ^{2}),
\label{ds}
\end{equation}%
where $R=a(t)r$ and $a(t)$ represents the scale factor of cosmic
expansion. The apparent horizon is defined as a marginally trapped
surface on which the expansion of the relevant outgoing null
geodesics vanishes. Thermodynamic quantities, such as entropy and
temperature, can be associated with this surface. Here, we take
the entropy associated with the apparent horizon ($S_h$) to be of
the Kaniadakis form \cite{sheykhi2024}
\begin{equation}  \label{SK2}
    S_h=S_{K}=\frac{1}{K}\sinh{(K S)},
\end{equation}
with $K$ representing the Kaniadakis parameter and $S$ being the standard Bekenstein--Hawking entropy associated with the apparent horizon, given explicitly by
\begin{equation}
    S=\frac{A_{h}}{4G} =\frac{\pi R_{h}^2}{G},
\end{equation}
where $G$ is the gravitational constant, while $A_{h}$ and $R_h$ denote the area and the radius of the apparent horizon, respectively. For a spatially flat FRW universe, the radius of the apparent horizon is $R_h = 1/H$, where $H = \dot{a}/a$ is the Hubble parameter
and the overdot represents differentiation with respect to cosmic time $t$.

Expanding the entropy \eqref{SK2} for small values of the Kaniadakis
parameter up to the leading-order correction, we obtain
\begin{equation} \label{Kani}
    S_{h}=S+\frac{K^2}{6}S^3.
\end{equation}
We adopt the above expression as the entropy associated with the apparent horizon. The corresponding horizon temperature is given by \cite{Hay1,Hay2,Bak,Cai2}
\begin{equation}  \label{temp}
    T_h=-\frac{1}{2\pi R_{h}}\left(1-\frac{\dot{R}_h}{2H R_h}\right).
\end{equation}
The content of the universe is described by a perfect fluid with total energy density $\rho$ and pressure $p$. Its energy-momentum tensor is
\begin{equation}
    \mathbb{T}_{\mu\nu}=(\rho+p)u_{\mu}u_{\nu}+pg_{\mu\nu},
    \label{Tmunu}
\end{equation}
where $u^{\mu}$ is the four-velocity of the fluid. Conservation of the energy-momentum tensor, $\nabla_{\mu}\mathbb{T}^{\mu\nu}=0$, then leads to the continuity equation
\begin{equation}
    \dot{\rho}+3H(\rho+p)=0.
    \label{cont}
\end{equation}

Let us now utilize the gravity-thermodynamics conjecture to derive
the modified Friedmann equations corresponding to Kaniadakis
entropy \eqref{Kani}. To this end, we apply the first law of
thermodynamics at the apparent horizon and combine it with the
continuity equation \eqref{cont}. The first law of thermodynamics
on the apparent horizon reads
\begin{equation}  \label{flaw}
    dE=T_h\,dS_h+WdV_h,
\end{equation}
where $S_h$ and $T_h$ denote the entropy and temperature
associated with the apparent horizon, given respectively by
Eqs.~\eqref{Kani} and~\eqref{temp}. Here, $E$ represents the total
energy within the apparent horizon, and $V_h$ is the enclosed
spatial volume, given by
\begin{equation}  \label{EnergyVolume}
    E=\rho V_h, \qquad V_h=\frac{4\pi}{3}R_h^3.
\end{equation}
Furthermore, the work density $W$ associated with the change in the horizon volume
is defined in terms of the energy density and pressure as \cite{Hay1}
\begin{equation}  \label{workEP}
W=\frac{1}{2}(\rho-p).
\end{equation}

Taking the differential of the Kaniadakis entropy in Eq.~\eqref{Kani}, we obtain
\begin{equation}\label{dKani}
    dS_{h}=\left(1+\frac{K^2}{2}S^2\right)\,dS,
\end{equation}
with
\begin{equation}
    dS=\frac{2\pi R_{h}{}\dot{R}_h}{G}\, dt.  \notag
\end{equation}
Accordingly, substituting the above expression \eqref{dKani}, together with the
temperature \eqref{temp}, the volume \eqref{EnergyVolume}, and the work
density \eqref{workEP}, into the first law \eqref{flaw}, we arrive at
\begin{equation}\label{dE1}
    dE=[2\pi R_{h}^{2}\left( \rho -p\right) -(1-\dot{R}_{h}/2)(1+K^{2}S^{2}/2)/G]%
    \dot{R}_{h}dt.
\end{equation}
In addition, differentiating the total energy expression in Eq.~\eqref{EnergyVolume} and applying the continuity equation \eqref{cont} gives
\begin{equation}\label{dE2}
    dE=-4\pi \lbrack p+\rho ( 1-\dot{R}_{h}) ]R_{h}^{2}dt.
\end{equation}
Making use of Eqs.~\eqref{dE1} and \eqref{dE2}, along with the continuity equation \eqref{cont}, we have
\begin{equation}
\left(1+\frac{K^{2}\pi ^{2}}{2G^{2}}R_{h}^4\right) \frac{d R_{h}}{R_{h}^{3}}%
=- \frac{4\pi G}{3}d\rho .
\end{equation}
Integrating the above equation, the modified Friedmann equation takes the form \cite{sheykhi2024}
\begin{equation}  \label{FFEq}
H^2-\alpha H^{-2}=\frac{8\pi G}{3}(\rho+{\rho_{\Lambda}}),
\end{equation}
where
\begin{equation}
\rho_{\Lambda}=\frac{\Lambda}{8 \pi G},\qquad \alpha=\frac{K^2 \pi ^2}{2G^2},
\notag
\end{equation}
and we used the relation $R_h = 1/H$ for the apparent horizon
radius. Here, $\Lambda$ is the integration constant identified
with the cosmological constant. Clearly, for $\alpha=0$,
Eq.~\eqref{FFEq} reduces to the standard Friedmann equation of
general relativity with a cosmological constant.

In the following section, we investigate the cosmological dynamics
governed by the modified Friedmann equation~\eqref{FFEq},
considering a ghost dark energy component that may interact with
ordinary matter.
\section{General Ghost dark energy in Kaniadakis cosmology}\label{GDEKaniadakis}
In this section, we examine the cosmological evolution of a
spatially flat universe containing pressureless matter and
generalized ghost dark energy within the Kaniadakis entropy
framework. In the standard ghost dark energy model, the dark
energy density is assumed to scale linearly with the Hubble
parameter. Here, we consider a more general form of the dark
energy density by including an additional term proportional to
$H^2$. This extension has been explored as a phenomenological
approach to the cosmological constant and cosmic coincidence
problems \cite{cai2012more}.

The first modified Friedmann equation in the presence of general
ghost dark energy in Kaniadakis cosmology reads \cite{sheykhi2024}
\begin{equation}  \label{1MFEq}
H^2-\alpha H^{-2}=\frac{8\pi G}{3}(\rho_{m}+\rho_{D}),
\end{equation}
where $\rho_m$ and $\rho_D$ are the energy densities of ordinary matter and GGDE, respectively. Accordingly, the energy density of GGDE is given by \cite{cai2012more}
\begin{equation}
    \rho _{D}=\beta H+\gamma H^{2},  \label{EDGDE}
\end{equation}%
where $\beta$ and $\gamma$ are parameters with dimensions $[\mathit{energy}]^3$ and $[\mathit{energy}]^2$, respectively, and $\beta$ is associated with the QCD ghost contribution. Furthermore, the continuity equations accounting for the interaction between matter and GGDE can be written as
\begin{eqnarray}  \label{conseq1}
&&\dot{\rho}_{D}+3H\rho_{D}(1+w_{D})=-Q, \\
&&\dot{\rho}_{m}+3H\rho_{m}=Q,  \label{conseq2}
\end{eqnarray}
where $w_D = p_D/\rho_D$ denotes the equation-of-state parameter
of GGDE, and $Q$ characterizes a possible interaction between the
dark energy and the matter sectors. It is worth mentioning that
introducing an interaction between dark sector components leads to
better consistency with observations
\cite{Bertolami:2007zm,Olivares:2005tb,Yang2026,Silva2025}. On the
other hand, there is no theoretical reason against the assumption
of interaction.
 A simple model for the interaction between matter and the GGDE
assumes an energy-transfer rate that depends on the Hubble
parameter and the total energy density, given by
\begin{equation}\label{Qint}
    Q=3b^2H\rho_{\mathrm{cr}},
\end{equation}
where $\rho_{\mathrm{cr}}=\rho_m+\rho_D$ is the total energy density and $b^2$ is a dimensionless coupling parameter that determines the strength of the interaction.
Taking the time derivative of the first modified Friedmann equation~\eqref{1MFEq}, one can write
\begin{equation}
\frac{\dot{H}}{H}=\frac{4\pi G\dot{\rho}_{cr}}{3(H^{2}-\alpha H^{-2})}%
\left( \frac{H^{2}+\alpha H^{-2}}{H^{2}-\alpha H^{-2}}\right) ^{-1},
\end{equation}
which, upon using Eq.~\eqref{1MFEq}, takes the form
\begin{equation}
\frac{\dot{H}}{H}=\frac{\dot{\rho}_{cr}}{2\rho _{cr}}\left( 1+\frac{3\alpha
    H^{-2}}{4\pi G{\rho _{cr}}}\right) ^{-1}.
\end{equation}
With the help of the continuity equations~\eqref{conseq1} and~\eqref{conseq2}, we obtain
\begin{equation}
\frac{\dot{H}}{H}=-\frac{3}{2}H(1+w_{D}\,\Omega _{D})\left(
1+\frac{3\alpha
        H^{-2}\Omega _{D}}{4\pi G\rho _{D}}\right) ^{-1},
\end{equation}
where $\Omega _{D}=\rho _{D}/\rho _{cr}$  is the fractional energy density of GGDE. Substituting $\rho_D$ from Eq.~\eqref{EDGDE} into the above expression, we arrive at
\begin{equation}
\frac{\dot{H}}{H}=-\frac{3}{2}H(1+w_{D}\,\Omega _{D})\left( 1+\frac{\lambda
\,\Omega _{D}}{H^{3}\left( 1+\epsilon H\right) }\right) ^{-1},
\end{equation}%
in which $\lambda =3\alpha /(4\pi \beta G)$ and $\epsilon =\gamma /\beta $.
When $\epsilon = 0$, this expression reduces to the one given for the GDE case in Ref.~\cite{dezhakam2026ghost}. For small deviations from the standard entropy and the GDE model, we find
\begin{equation}
\frac{\dot{H}}{H}=-\frac{3}{2}H(1+w_{D}\,\Omega _{D})\left( 1-\frac{\lambda
\,\Omega _{D}}{H^{3}}\left( 1-\epsilon H\right) \right) .  \label{Hdot}
\end{equation}
Using the continuity equation for GGDE \eqref{conseq1} and the
interaction term \eqref{Qint}, along with Eq.~\eqref{Hdot}, the
equation-of-state parameter of GGDE is obtained as
\begin{align}
& w_{D}=-  \notag \\
& \frac{2\,b^{2}/\Omega _{D}+\left[ 1+(1-\epsilon H)(1+2\epsilon H)\,\lambda
\Omega _{D}/H^{3}\right] /(1+\epsilon H)}{2-\Omega _{D}(1+2\epsilon H)\left(
1-\lambda \,(1-\epsilon H)\Omega _{D}/H^{3}\right) /(1+\epsilon H)}.
\end{align}
Expanding the numerator and denominator to first order in $\epsilon$, we obtain
\begin{equation} \label{omegaD}
w_{D}=-\frac{1+2\,b^{2}/\Omega _{D}+\lambda \,\Omega _{D}/H^{3}-\epsilon H}{%
2-\Omega _{D}\left( 1-\lambda \,\Omega _{D}/H^{3}+\epsilon H\right) }.
\end{equation}
Furthermore, differentiating the fractional energy density of GGDE with respect to time and invoking Eq.~\eqref{1MFEq} leads to
\begin{equation}
\frac{\dot{\Omega}_{D}}{\Omega _{D}}=-\frac{\dot{H}\left( 1+2\lambda
\,\Omega _{D}/H^{3}\right) }{H\left( 1+\epsilon H\right) },
\end{equation}
which, upon introducing the new variable \textquotedblleft $\ln a$\textquotedblright, may be written as
\begin{align}
 \frac{\Omega _{D}^{\prime }}{\Omega _{D}}=&-3\left( 1-\Omega _{D}-b^{2}\right)  \notag \\
&\times \frac{ (1-\lambda \,\Omega _{D}\left[
1-\epsilon H\right] /H^{3})\left( 1+2\lambda \,\Omega _{D}/H^{3}\right) }{%
\left( 2-\Omega _{D}\left[ 1-\lambda \,\Omega _{D}/H^{3}+\epsilon H\right]
\right) \left( 1+\epsilon H\right) },  \label{OmegaD}
\end{align}
where a prime indicates a derivative with respect to $\ln a$. In
the limit $\epsilon=0$, the standard ghost dark energy model in
Kaniadakis cosmology is recovered \cite{dezhakam2026ghost}.
Evaluating the dynamical behavior of $\Omega_D$ requires knowledge
of the Hubble parameter $H$, which is determined by the first
modified Friedmann equation. Substituting the GGDE density
\eqref{EDGDE} into Eq.~\eqref{1MFEq} gives the following equation
for $H$
\begin{equation}
\left( \frac{3}{4\pi \beta G}-\frac{2\epsilon }{\Omega _{D}}\right)
H^{2}-\lambda \,H^{-2}-\frac{2H}{\Omega _{D}}=0.  \label{MFFN}
\end{equation}
Once $H$ is obtained from the equation above, one can numerically
solve Eq.~\eqref{OmegaD} for $\Omega_D$ and study the cosmological
evolution of the model. A crucial cosmological parameter
describing the evolution of the universe is the deceleration
parameter, defined as
\begin{equation}
q=-1-\frac{\dot{H}}{H^{2}},
\end{equation}
which can identify the transition time of the universe from
decelerated to accelerated expansion. Substituting
Eqs.~\eqref{Hdot} together with \eqref{omegaD} into the above
definition, we obtain the deceleration parameter for GGDE in
Kaniadakis cosmology as
\begin{equation} \label{Eq:q}
q=-1+3\frac{\left( 1-\Omega _{D}-b^{2}\right) \left( 1-\lambda \,\Omega _{D}%
\left[ 1-\epsilon H\right] /H^{3}\right) }{2-\Omega _{D}\left( 1-\lambda
\,\Omega _{D}/H^{3}+\epsilon H\right) }.
\end{equation}
Setting $\epsilon=0$ gives the expression for the deceleration
parameter in the standard GDE scenario with Kaniadakis corrections
\cite{dezhakam2026ghost}. The next section is devoted to the
numerical analysis of the model, including its cosmological
evolution, an assessment of its stability against perturbations
based on the squared sound speed, and the statefinder diagnostic
for distinguishing it from the standard $\Lambda$CDM model.
\section{Numerical Analysis of Kaniadakis GGDE (KGGDE) Model}\label{Numerical}
We now numerically investigate the cosmological dynamics governed
by Eqs.~\eqref{OmegaD} and~\eqref{MFFN}. Our attention is focused
on the effects of the Kaniadakis parameter $\lambda$, the
interaction strength $b^2$, and the GGDE parameter $\epsilon$ on
the evolution of the universe. For this purpose, we introduce the
dimensionless parameters $\lambda_r=\lambda/H_0^3$ and
$\epsilon_r=\epsilon H_0$ and restrict both to small values. We
set the present-day GGDE density parameter to $\Omega_{D0}=0.69$.
Evaluating the first modified Friedmann equation at the present
epoch then fixes $\beta$ as
\begin{equation}
    \beta=\frac{3H_0\Omega_{D0}}{4\pi G\left(2+\lambda_r\Omega_{D0}+2\epsilon_r\right)}.
\end{equation}
Throughout the numerical analysis, we choose the model parameters such that the small-deviation approximation used in deriving Eqs.~\eqref{Hdot} and~\eqref{omegaD} remains valid.
\begin{figure}[tbp]
    \centering
    \includegraphics[scale=0.9]{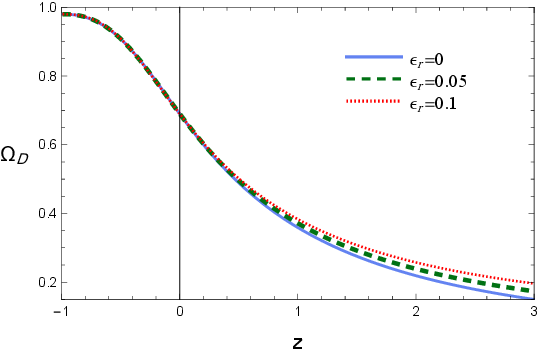} \includegraphics[scale=0.9]{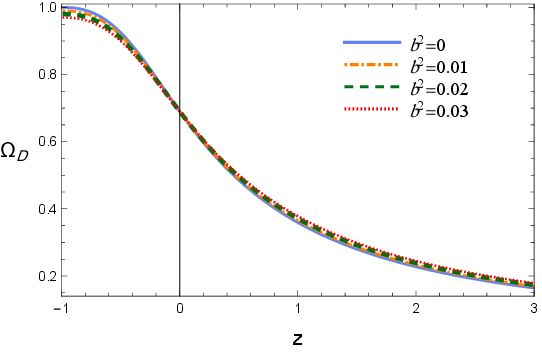} \vspace{%
        2mm}
    \caption{Evolution of the dark energy density parameter $\Omega_D$ as a function of redshift $z$ for $\lambda_r=0.2$. In upper panel we set $b^2 = 0.02$ while
        in lower panel we take $\protect\epsilon_r = 0.05$.}
    \label{fig:OmegaD}
\end{figure}
\begin{figure}[tbp]
    \centering
    \includegraphics[scale=0.9]{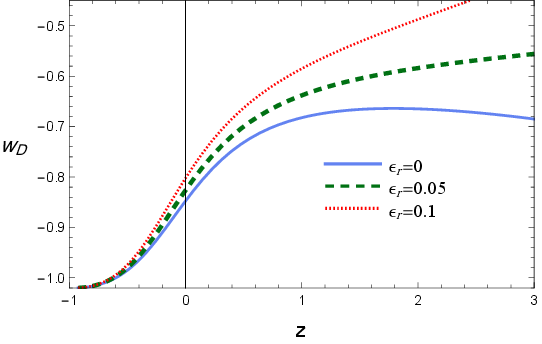} \includegraphics[scale=0.9]{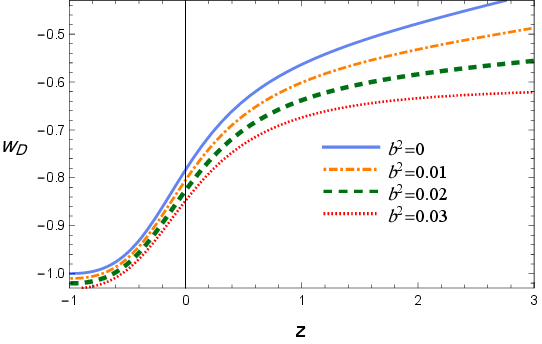} \vspace{%
        2mm}
    \caption{Evolution of the equation-of-state parameter $w_D$ of GGDE as a function of redshift $z$ for $\lambda_r=0.2$. In upper panel we set $b^2 = 0.02$ while
        in lower panel we take $\protect\epsilon_r = 0.05$}
    \label{fig:wD}
\end{figure}
\begin{figure}[tbp]
    \centering
    \includegraphics[scale=0.9]{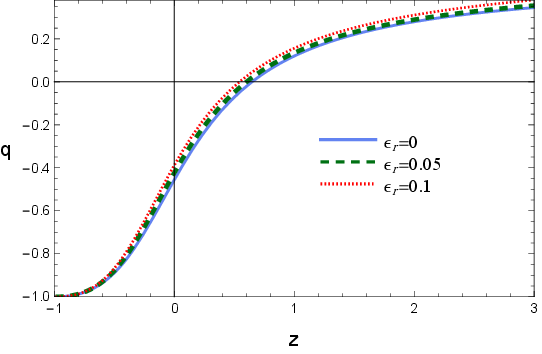} \includegraphics[scale=0.9]{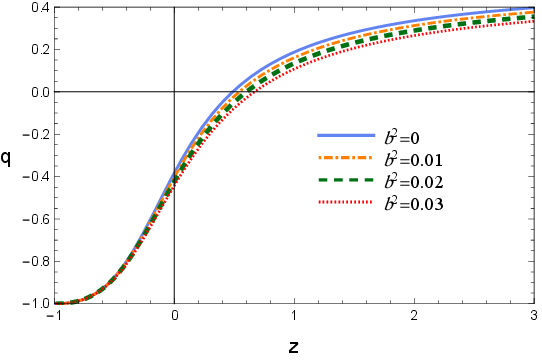} \vspace{%
        2mm}
    \caption{Evolution of the deceleration parameter $q$ as a function of redshift $z$ for $\lambda_r=0.2$. In upper panel we set $b^2 = 0.02$ while
        in lower panel we take $\protect\epsilon_r = 0.05$}
    \label{fig:q}
\end{figure}
Figures \ref{fig:OmegaD}--\ref{fig:q} illustrate the evolution of
the fractional dark energy density $\Omega_D$, the
equation-of-state parameter $w_D$, and the deceleration parameter
$q$ as functions of redshift $z$ for different values of the
interaction strength $b^2$ and the GGDE parameter $\epsilon_r$,
while keeping $\lambda_r=0.2$ fixed. As shown in
Fig.~\ref{fig:OmegaD}, the GGDE density parameter $\Omega_D$
remains subdominant at high redshifts ($z\gg1$). As the universe
expands, $\Omega_D$ gradually increases and eventually becomes the
dominant component in the far future ($z\to-1$). The upper panel
of Fig.~\ref{fig:OmegaD} displays the evolution of $\Omega_D$ for
different values of $\epsilon_r$, with the interaction strength
fixed at $b^2=0.02$. The parameter $\epsilon_r$ has little effect
on $\Omega_D$ around the present epoch and in the far future, but
its impact becomes more noticeable at high redshifts, where larger
values of $\epsilon_r$ lead to a modest increase in $\Omega_D$.
This point is significant because increasing $\epsilon_r$ denotes
more contribution from the leading term in $\rho_{GGDE} $
accounted as an early dark energy effect. The lower panel of
Fig.~\ref{fig:OmegaD} depicts the effect of the interaction
strength $b^2$ on the evolution of $\Omega_D$, with
$\epsilon_r=0.05$ held fixed. Increasing $b^2$ leads to a slight
rise in $\Omega_D$ at high redshifts, whereas a small decrease is
observed at far future. The behavior of the dark energy
equation-of-state parameter $w_D$ as a function of redshift $z$ is
presented in Fig.~\ref{fig:wD}. As seen in the upper panel,
$\epsilon_r$ has little effect on $w_D$ in the far future, but its
influence becomes more pronounced at higher redshifts. Hence,
higher values of $\epsilon_r$ shift $w_D$ toward less negative
values both around the present epoch and at earlier times. On the
other hand, the lower panel indicates that the interaction
strength $b^2$ has the opposite effect on $w_D$: increasing $b^2$
leads to lower values of $w_D$ throughout the redshift range
considered, with a more pronounced impact at high redshifts. A
notable feature of the interacting model is that $w_D$ crosses the
phantom divide ($w_D=-1$) and moves slightly into the phantom
regime at late times, whereas no such crossing occurs in the
absence of interaction. This point is the same as the standard GDE
as well as the GGDE ,\cite{GDESh1,GDESh2,GDESh3},which denotes
that introducing the Kanidakis corrections to the underlying
gravity has no pronounced impact on this issue. Furthermore, in
the far future ($z\to-1$), the curves converge to a common
asymptotic value that is independent of $\epsilon_r$ but varies
with the interaction strength $b^2$. The evolution of the
deceleration parameter $q$ as a function of redshift is presented
in Fig.~\ref{fig:q}. For all parameter combinations considered,
$q$ changes sign from positive to negative, marking the transition
from an early decelerated phase to the current accelerated
expansion at $z_t\simeq 0.4\text{--}0.6$. In the far future ($z\to
-1$), $q$ approaches $-1$, indicating a de Sitter-like
expansion(which reminds a future big rip singularity). As seen in
the upper panel, varying $\epsilon_r$ has only a modest influence
on $q$, with larger values shifting the transition redshift toward
lower values. By contrast, the lower panel indicates that
increasing the interaction strength $b^2$, makes the model to
enter acceleration era earlier and consequently leads to a more
negative value of $q$ at the present epoch. The rest of this
section is devoted to examining the stability of the GGDE model
via the squared sound speed analysis and exploring its deviations
from $\Lambda$CDM using the statefinder diagnostic.
\subsection{Stability}
An important aspect of a viable dark energy model is its behavior
under small perturbations. The squared sound speed, $v_s^2$,
provides a useful measure for examining this behavior through a
semi Newtonian approach . When $v_s^2$ is positive, the model
could be stable against adiabatic perturbations, whereas a
negative value indicates an instability. Since pressureless matter
contributes no pressure, the total pressure of the cosmic fluid
comes entirely from the GGDE component. Accordingly, we define the
adiabatic squared sound speed as
\begin{equation}
v^2_{s}=\frac{dp_D}{d\rho_{cr}},
\end{equation}
in which $p_D$ denotes the pressure of the GGDE component and
$\rho_{\rm cr}=\rho_m+\rho_D$ is the total energy density of
matter and GGDE. Expressing the squared sound speed in terms of
time derivatives and using the definition of the equation-of-state
parameter, one can write $v_s^2$ explicitly as
\begin{equation}
v^2_{s}=\frac{\dot{p}_D}{\dot{\rho}_{cr}}=\frac{\dot{\rho}_D}{\dot{\rho}_{cr}%
}(w _{D}+\dot{w} _{D}\frac{\rho_D}{\dot{\rho}_{D}}).
\end{equation}
Combining the first modified Friedmann equation \eqref{1MFEq} with
the continuity equations \eqref{conseq1} and \eqref{conseq2},
substituting Eqs.~\eqref{Hdot}, \eqref{omegaD}, and
\eqref{OmegaD}, and simplifying the resulting expression gives the
squared sound speed as
\begin{align}
v_{s}^{2}=& \frac{\left( 1-\lambda \,\Omega _{D}\left[ 1-\epsilon H\right]
/H^{3}\right) }{\left( 1+\epsilon H\right) \left( 2-\Omega _{D}-\epsilon
H\Omega _{D}+\lambda \,\Omega _{D}^{2}/H^{3}\right) ^{2}}  \notag \\
& \times \left[ 3b^{2}\Omega _{D}\left( 1+4\epsilon H/3-\lambda \,\Omega _{D}%
\left[ 1+\epsilon H/3\right] /H^{3}\right) \right.  \notag \\
& -4b^{2}\left( 1+\lambda \,\Omega _{D}/H^{3}+\epsilon H\right) -\Omega
_{D}(1-\Omega _{D})  \notag \\
& \left. \times \left( 1-3\lambda \,\Omega _{D}\left[ 1+\epsilon H/3\right]
/H^{3}\right) \right] .
\end{align}
In the absence of the $\epsilon$-dependent contribution, the above
expression coincides with the squared sound speed of the GDE model
in the Kaniadakis framework \cite{dezhakam2026ghost}.
\begin{figure}[tbp]
\centering
\includegraphics[scale=0.9]{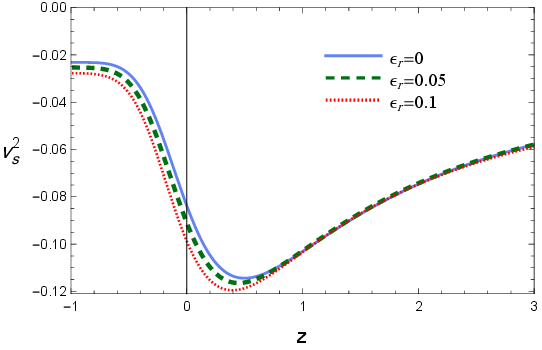} \includegraphics[scale=0.9]{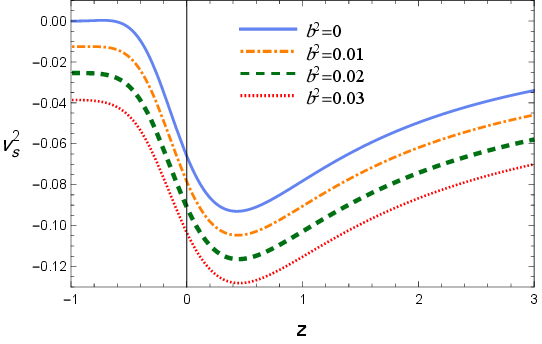} \vspace{%
2mm}
\caption{Squared sound speed $v_s^2$ as a function of redshift $z$ for $\lambda_r=0.2$. In upper panel we set $b^2 = 0.02$ while
in lower panel we take $\protect\epsilon_r = 0.05$}
\label{fig:vs2}
\end{figure}
Figure~\ref{fig:vs2} illustrates how the squared sound speed
$v_s^2$ varies with redshift for different values of $\epsilon_r$
and $b^2$, with $\lambda_r=0.2$. For all parameter choices
considered, $v_s^2$ remains negative throughout the redshift
interval shown, indicating that the GGDE model is unstable against
adiabatic perturbations. In the upper panel, the effect of
$\epsilon_r$ is mainly visible around the present epoch and in the
near future. Larger values of this parameter lead to more negative
values of $v_s^2$ in these periods, while the curves nearly
overlap at high redshifts. The lower panel shows a similar trend,
but with a stronger and more persistent effect: increasing the
interaction strength $b^2$ drives $v_s^2$ toward more negative
values across the entire redshift range considered. In the
non-interacting case ($b^2=0$), however, $v_s^2$ approaches zero
as the Universe evolves toward the far future. The most negative
values of $v_s^2$ occur around $z\simeq0.4$-$0.5$, which is
compatible to advent of phase transition$ (z_{tr})$). We conclude
this part by turning to the statefinder diagnostic to examine the
geometrical evolution of the GGDE model within the Kaniadakis
framework.
\subsection{Statefinder}
The statefinder diagnostic provides a convenient tool for
distinguishing different dark energy models from the standard
$\Lambda$CDM scenario. Introduced by Sahni \emph{et
al.}~\cite{Sahni:2002fz}, it is based on two dimensionless
parameters, $\{r,s\}$, defined in terms of the scale factor and its
time derivatives up to third order. These parameters provide
additional insight into the cosmic expansion history beyond what
can be inferred from the Hubble and deceleration parameters alone.
They are defined as \cite{Sahni:2002fz,Alam:2003sc}
\begin{align}  \label{rsdef}
r&=\frac{\dddot{a}}{aH^3}=2\,q^2+q-q^{\prime },  \notag \\
s&=\frac{r-1}{3(q-1/2)},
\end{align}
where $q$ denotes the deceleration parameter and a prime indicates
differentiation with respect to $\ln a$. For the $\Lambda$CDM
model, the statefinder pair remains at the fixed point
$\{r,s\}=\{1,0\}$, while departures from this point signal a
deviation from the standard $\Lambda$CDM expansion history.
\begin{figure}[tbp]
    \centering
    \includegraphics[scale=0.9]{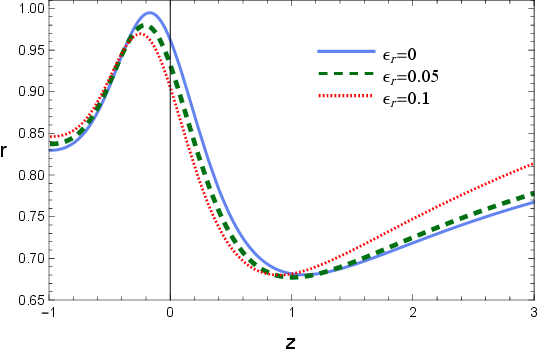} \includegraphics[scale=0.9]{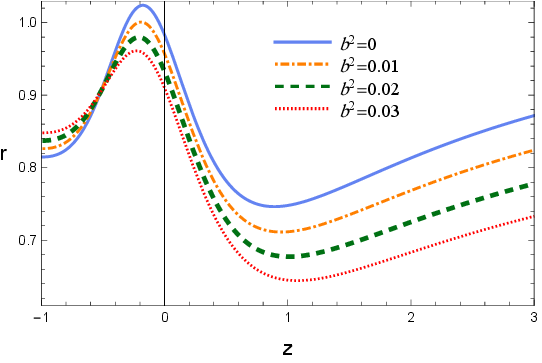} \vspace{%
        2mm}
    \caption{Statefinder parameter $r$ as a function of redshift $z$ for $\lambda_r=0.2$. In upper panel we set $b^2 = 0.02$ while
        in lower panel we take $\protect\epsilon_r = 0.05$}
    \label{fig:r}
\end{figure}
\begin{figure}[tbp]
    \centering
    \includegraphics[scale=0.9]{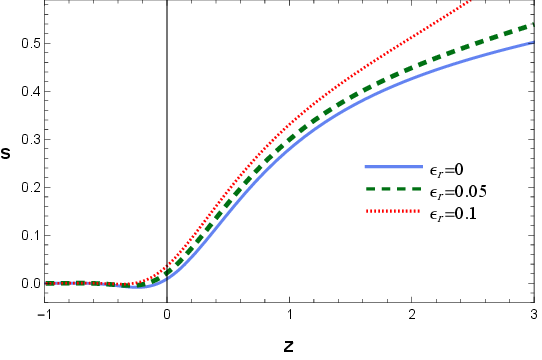} \includegraphics[scale=0.9]{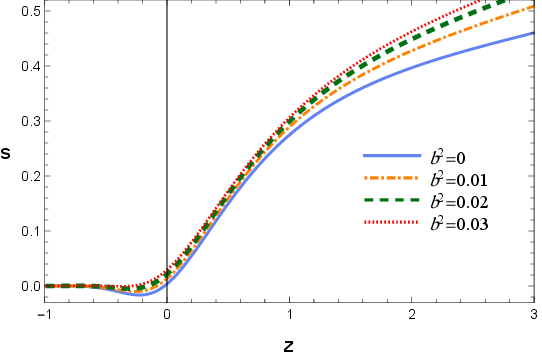}
    \vspace{        2mm}
    \caption{Statefinder parameter $s$ as a function of redshift $z$ for $\lambda_r=0.2$. In upper panel we set $b^2 = 0.02$ while
        in lower panel we take $\protect\epsilon_r = 0.05$}
    \label{fig:s}
\end{figure}

Substituting the deceleration parameter \eqref{Eq:q} into the
definitions of $r$ and $s$ in Eq.~\eqref{rsdef} and simplifying,
we obtain the statefinder pair for the GGDE model within the
Kaniadakis framework as
\begin{align}
r& =-\frac{\left[ 10\Omega _{D}^{3}\left( 1+2\epsilon H/5-3\lambda \,\Omega
_{D}\left[ 1-3\epsilon H/5\right] /H^{3}\right) \right. }{\left( 1+\epsilon
H\right) \left( 2-\Omega _{D}-\epsilon H\Omega _{D}+\lambda \,\Omega
_{D}^{2}/H^{3}\right) ^{3}}  \notag \\
& -6\Omega _{D}^{2}\left( 4-6b^{2}+3(1-2b^{2})\epsilon H-\lambda \Omega
_{D}/H^{3}\right.  \notag \\
& \left. \times \left[ 5(1-3b^{2})-(5-3b^{2})\epsilon H\right] \right)
+3\Omega _{D}  \notag \\
& \times \left( 7-24b^{2}+9b^{4}+4\left[ 2-6b^{2}+3b^{4}\right] \epsilon
H\right.  \notag \\
& \left. +\lambda \Omega _{D}/H^{3}\left[ 11+18b^{2}-21b^{4}+\left(
5-6b^{2}-3b^{4}\right) \epsilon H\right] \right)  \notag \\
& \left. -4\left( \left[ 2-9b^{2}+9b^{4}\right] \left( 1+\epsilon H\right)
+9\lambda (1-b^{2})\,\Omega _{D}/H^{3}\right) \right] ,
\end{align}%
and
\begin{align}
s& =-\frac{2\left( 1-b^{2}-\Omega _{D}\right) \left( 2b^{2}+\Omega _{D}(%
\left[ 1-\epsilon H\right] \right. }{\left( 1+\epsilon H\right) \left(
2-\Omega _{D}-\epsilon H\Omega _{D}+\lambda \,\Omega _{D}^{2}/H^{3}\right)
^{2}}  \notag \\
& \left. +\lambda (\left[ 2-2b^{2}\right] (1-\epsilon H)-\left[ 1-2\epsilon H%
\right] \Omega _{D})\,\Omega _{D}/H^{3}\right) ^{-1}  \notag \\
& \times \left[ 4\left( b^{2}\left[ 1+\epsilon H\right] -\lambda \,\Omega
_{D}/H^{3}\right) +\Omega _{D}(1-3b^{2}\right.  \notag \\
& \times \left[ 1+4\epsilon H/3\right] +\lambda (1+3\epsilon H+7b^{2}\left[
1+\epsilon H/7\right] )\,\,  \notag \\
& \left. \times \Omega _{D}/H^{3})-\Omega _{D}^{2}\left( 1-3\lambda \left[
1-\epsilon H\right] \,\Omega _{D}/H^{3}\right) \right] .
\end{align}
Setting $\epsilon$ to zero recovers the statefinder results
previously obtained for the standard GDE scenario with Kaniadakis
corrections~\cite{dezhakam2026ghost}. The statefinder pair
$\{r,s\}$ is plotted against redshift in Figs.~\ref{fig:r}
and~\ref{fig:s} for several choices of $\epsilon_r$ and $b^2$,
with $\lambda_r=0.2$ held fixed. At the present epoch, both
statefinder parameters depart from their $\Lambda$CDM values,
indicating a deviation of the GGDE model from the standard
cosmological scenario. At higher redshifts, $s$ increases
steadily, reaching approximately $0.5$ at $z=3$, whereas $r$
remains below unity and reaches a minimum of about $0.65$--$0.75$
around $z\simeq1$. As the universe evolves toward the near future,
the statefinder pair moves closer to the $\Lambda$CDM fixed point
$\{r,s\}=\{1,0\}$, with $r$ reaching a peak close to unity and $s$
approaching zero. This approach is only temporary, however: in the
far future, $r$ decreases again and settles at about
$0.82$--$0.85$, while $s$ remains close to zero. The model
parameters also affect the distance from the $\Lambda$CDM fixed
point. Increasing $\epsilon_r$ raises $s$ at high redshifts and
lowers $r$ both at the present epoch and near its future maximum.
A larger interaction strength $b^2$ has a similar effect on $r$,
reducing it over most of the redshift range, while producing a
slight increase in $s$. One should note that according to
statefinder diagnostic, taking to account the GGDE instead of GDE
\cite{dezhakam2026ghost}, leads to more distance form
$\Lambda$CDM.
\section{Closing remarks} \label{closing}
In this paper, we have investigated the cosmological consequences
of the generalized ghost dark energy (GGDE) model within the
framework of Kaniadakis cosmology. Starting from the Kaniadakis
entropy and employing the thermodynamics-gravity conjecture at the
apparent horizon of a spatially flat FRW universe, we derived the
modified Friedmann equations, which contain a correction term of
order $K^2$ relative to the standard Friedmann equation. We then
considered a generalized ghost dark energy component whose energy
density includes both the linear Hubble term and a term
proportional to $H^2$, and allowed for a possible interaction
between the dark energy and pressureless matter. Using the
continuity equations together with the modified Friedmann
equation, we obtained the evolution equations for the GGDE density
parameter $\Omega_D$, the equation-of-state parameter $w_D$, and
the deceleration parameter $q$, and solved them numerically for
small deviations from the standard entropy and the standard GDE
model, i.e., for small values of the dimensionless parameters
$\lambda_r$ and $\epsilon_r$.

Our numerical analysis shows that the GGDE density parameter
remains subdominant at high redshifts and gradually increases with
cosmic expansion, eventually approaches to $\Omega_D=1$, in
the far future ($z\to-1$). The parameter $\epsilon_r$ has only a
mild effect on $\Omega_D$ around the present epoch, while its
influence becomes more noticeable at high redshifts. The
interaction strength $b^2$, on the other hand, produces a slight
increase in $\Omega_D$ at high redshifts and a small decrease at
late times. The equation-of-state parameter $w_D$ exhibits a
qualitatively different behavior depending on the presence of
interaction: in the interacting case, $w_D$ crosses the phantom
divide ($w_D=-1$) and moves slightly into the phantom regime at
late times, whereas no such crossing occurs in the non-interacting
scenario. Moreover, increasing $\epsilon_r$ shifts $w_D$ toward
less negative values, while increasing $b^2$ drives it toward more
negative values, with the effect being more pronounced at high
redshifts. For the deceleration parameter, we find that $q$
changes sign from positive to negative, marking the transition
from an early decelerated phase to the current accelerated
expansion at $z_t\simeq 0.4$--$0.6$, and approaches $-1$ in the
far future, indicating a de Sitter-like expansion. Increasing
$b^2$ shifts the transition redshift to higher values and leads to
a more negative value of $q$ at the present epoch, whereas varying
$\epsilon_r$ has only a modest influence on $q$.

We then examined the stability of the model against adiabatic
perturbations by computing the squared sound speed $v_s^2$. For
all parameter combinations considered, $v_s^2$ remains negative
throughout the redshift interval shown, indicating that the GGDE
model is classically unstable against perturbations. Larger values
of $\epsilon_r$ lead to more negative values of $v_s^2$ around the
present epoch and in the near future, while increasing the
interaction strength $b^2$ drives $v_s^2$ toward more negative
values across the entire redshift range. In the non-interacting
case ($b^2=0$), however, $v_s^2$ approaches zero as the universe
evolves toward the far future. It is important to emphasize that
this instability is not a consequence of the Kaniadakis entropy.
As we have shown, a comprehensive instability analysis of GDE in
standard cosmology, with and without interaction, already yields a
negative squared sound speed \cite{GDESh1}. Therefore, the
instability found here is a characteristic feature of the GDE
model itself and does not arise from the Kaniadakis corrections.

Finally, we performed a statefinder diagnostic to distinguish the
GGDE model in the Kaniadakis framework from the standard
$\Lambda$CDM scenario. At the present epoch, both statefinder
parameters depart from their $\Lambda$CDM values, indicating a
deviation of the model from the standard cosmological picture. As
the universe evolves toward the near future, the statefinder pair
moves closer to the $\Lambda$CDM fixed point $\{r,s\}=\{1,0\}$,
although this approach is only temporary: in the far future, $r$
decreases again while $s$ remains close to zero. We also found
that increasing $\epsilon_r$ raises $s$ at high redshifts and
lowers $r$ both at the present epoch and near its future maximum,
while a larger interaction strength $b^2$ reduces $r$ over most of
the redshift range and produces a slight increase in $s$.

The results presented here suggest several directions for future
work. A natural extension would be to confront the GGDE model in
Kaniadakis cosmology with current observational data, including
type Ia supernovae, cosmic chronometers, baryon acoustic
oscillations, and cosmic microwave background measurements, in
order to constrain the parameters $\lambda$, $\epsilon$, and
$b^2$. It would also be interesting to study the growth of cosmic
structures and the implications of the instability found here for
structure formation, as well as to examine the model in the
context of more general entropy corrections and modified gravity
scenarios. We leave these questions for future investigations.
\acknowledgments{We are grateful to Shiraz University Research
Council.}


\begin{thebibliography}{99}

\bibitem{riess1998} A. G. Riess et al., \textit{Observational Evidence from Supernovae for an Accelerating Universe and a Cosmological Constant},
 Astron. J. {\bfseries 116}, 1009 (1998), [arXiv:astro-ph/9805201].

\bibitem{perlmutter1999} S. Perlmutter et al., \textit{Measurements of $\Omega$ and $\Lambda$ from 42 High-Redshift Supernovae},
Astrophys. J. {\bfseries 517}, 565 (1999),
[arXiv:astro-ph/9812133].

\bibitem{spergel2003} D. N. Spergel et al., \textit{First-Year Wilkinson Microwave Anisotropy Probe (WMAP) Observations:
Determination of Cosmological Parameters}, Astrophys. J. Suppl.
{\bfseries 148}, 175 (2003).

\bibitem{tegmark2004} M. Tegmark et al., \textit{Cosmological parameters from SDSS and WMAP}, Phys. Rev. D {\bfseries 69}, 103501 (2004), [arXiv:astro-ph/0310723].

\bibitem{weinberg1989} S. Weinberg, \textit{The Cosmological Constant Problem}, Rev. Mod. Phys. {\bfseries 61}, 1 (1989).

\bibitem{peebles2003} P. J. E. Peebles and B. Ratra, \textit{The Cosmological Constant and Dark Energy}, Rev. Mod. Phys. {\bfseries 75}, 559 (2003), [arXiv:astro-ph/0207347].

\bibitem{ratra1988} B. Ratra and P. J. E. Peebles, \textit{Cosmological Consequences of a Rolling Homogeneous Scalar Field}, Phys. Rev. D {\bfseries 37}, 3406 (1988).

\bibitem{wetterich1988} C. Wetterich, \textit{Cosmology and the Fate of Dilatation Symmetry}, Nucl. Phys. B {\bfseries 302}, 668 (1988).

\bibitem{caldwell2002} R. R. Caldwell, \textit{A Phantom Menace?}, Phys. Lett. B {\bfseries 545}, 23 (2002), [arXiv:astro-ph/9908168].

\bibitem{nojiri2011} S. Nojiri and S. D. Odintsov, \textit{Unified cosmic history in modified gravity: from $F(R)$ theory to Lorentz non-invariant models},
Phys. Rept. {\bfseries 505}, 59 (2011).

\bibitem{mli2004} M. Li, \textit{A Model of Holographic Dark Energy}, Phys. Lett. B {\bfseries 603}, 1 (2004), [arXiv:hep-th/0403127].

\bibitem{wang} S. Wang, Y. Wang, M. Li, \textit{Holographic dark energy}, Phys. Rep. {\bfseries 696}, 1 (2017), [arXiv:1612.00345].

\bibitem{urban2010a} F. R. Urban and A. R. Zhitnitsky, \textit{The QCD nature of Dark Energy}, Nucl. Phys. B {\bfseries 835}, 135 (2010), [arXiv:0909.2684].

\bibitem{urban2010b} F. R. Urban and A. R. Zhitnitsky, \textit{Large-Scale Magnetic Fields, Dark Energy and QCD}, Phys. Rev. D {\bfseries 82}, 043506 (2010),[arXiv:0912.3248].

\bibitem{cai2011notes} R. G. Cai, Z. L. Tuo, H. B. Zhang, and Q. Su, \textit{Notes on Ghost Dark Energy}, Phys. Rev. D {\bfseries 84}, 123501 (2011), [arXiv:1011.3212].

\bibitem{GDESh1} E. Ebrahimi, A. Sheykhi, \textit{Instability of QCD ghost dark energy model}, Int. J. Mod. Phys. D {\bfseries 20}, No. 12, 2369 (2011).

\bibitem{GDESh2} A. Sheykhi, M. Sadegh Movahed, \textit{Interacting ghost dark energy in non-flat universe}, Gen. Relativ. Gravit. {\bfseries 44}, 449 (2012).

\bibitem{GDESh3} E. Ebrahimi, A. Sheykhi, \textit{Interacting ghost dark energy in Brans--Dicke theory}, Phys. Lett. B {\bfseries 706}, 19 (2011).

\bibitem{Biswas:2018voo} M.~Biswas, U.~Debnath, S.~Ghosh and B.~K.~Guha, \textit{Study of QCD generalized ghost dark energy in FRW universe}, Eur. Phys. J. C
\textbf{79}, 659 (2019), [arXiv:1809.04944].

\bibitem{gul2025} M.~Z. Gul, M.~Sharif, S.~A. Qureshi, and B.~Dayanandan,
\textit{Comprehensive study of generalized ghost dark energy in
$f(Q,L_m)$ gravity: New insights into cosmic dynamics}, Eur. Phys.
J. Plus \textbf{140}, 18 (2025).

\bibitem{Ebr}E. Ebrahimi, H. Golchin, A. Mehrabi, S. M. S. Movahed, \textit{Consistency of nonlinear interacting ghost dark energy with recent
observations}, Int. J. Mod. Phys. D, Vol. {\bf26}, 1750124,
(2017), [arXiv:1611.06551].

\bibitem{Kumar} A. Kumar, \textit{Observational constraints on ghost dark energy in \(f(Q,L_m)\) gravity: a Bayesian and machine learning
analysis}, Eur. Phys. J. Plus {\bf141}, 1052 (2026).

\bibitem{cai2012more} R. G. Cai, Z.L. Tuo, Y. B. Wu, and Y. Zhao, \textit{More on QCD ghost dark energy}, Phys. Rev. D {\bfseries 86}, 023511 (2012), [arXiv:1201.0174].

\bibitem{malekjani2013} M. Malekjani, \textit{Cosmography of interacting generalized QCD ghost dark energy}, Astrophys. Space Sci. {\bfseries 343}, 733 (2013), [arXiv:1202.4186].

\bibitem{Malek} M. Malekjani and A. Khodam-Mohammadi, \textit{Statefinder diagnosis and the interacting ghost model of dark energy}, Astrophys. Space Sci. {\bfseries 343}, 451 (2013), [arXiv:1202.4154].

\bibitem{jacobson1995} T. Jacobson, \textit{Thermodynamics of spacetime: The Einstein equation of state}, Phys. Rev. Lett. {\bfseries 75}, 1260 (1995), [arXiv:gr-qc/9504004].

\bibitem{padmanabhan2005} T. Padmanabhan, \textit{Gravity and the thermodynamics of horizons}, Phys. Rept. {\bfseries 406}, 49 (2005), [arXiv:gr-qc/0311036].

\bibitem{padmanabhan2010} T. Padmanabhan, \textit{Thermodynamical aspects of gravity: New insights}, Rept. Prog. Phys. {\bfseries 73}, 046901 (2010), [arXiv:0911.5004].

\bibitem{cai2005} R.-G. Cai and S. P. Kim, \textit{First law of thermodynamics and Friedmann equations of Friedmann-Robertson-Walker universe}, J. High Energy Phys. {\bfseries 0502}, 050 (2005), [arXiv:hep-th/0501055].

\bibitem{wang2} B. Wang, Y. Gong, E. Abdalla, \textit{Thermodynamics of an accelerated expanding universe}, Phys. Rev. D {\bfseries 74}, 083520 (2006), [arXiv:gr-qc/0511051].

\bibitem{Cai2} M. Akbar and R. G. Cai, \textit{Thermodynamic behavior of the Friedmann equation at the apparent horizon of the FRW universe}, Phys. Rev. D {\bfseries 75}, 084003 (2007), [arXiv:hep-th/0609128].

\bibitem{kaniadakis2002} G. Kaniadakis, \textit{Statistical mechanics in the context of special relativity}, Phys. Rev. E {\bfseries 66}, 056125 (2002), [arXiv:cond-mat/0210467].

\bibitem{kaniadakis2005} G. Kaniadakis, \textit{Statistical mechanics in the context of special relativity. II}, Phys. Rev. E {\bfseries 72}, 036108 (2005), [arXiv:cond-mat/0507311].

\bibitem{sheykhi2024} A. Sheykhi, \textit{Corrections to Friedmann equations inspired by Kaniadakis entropy}, Phys. Lett. B {\bfseries 850}, 138495 (2024), [arXiv:2302.13012].

\bibitem{lymperis2021} A. Lymperis, S. Basilakos, and E. N. Saridakis, \textit{Modified cosmology through Kaniadakis horizon entropy}, Eur. Phys. J. C {\bfseries 81}, 1037 (2021), [arXiv:2108.12366].

\bibitem{luciano2022} G. G. Luciano, \textit{Modified Friedmann equations from Kaniadakis entropy and cosmological implications on baryogenesis and Li-abundance}, Eur. Phys. J. C {\bfseries 82}, 314 (2022).

\bibitem{Shey2} M. Kord Zangeneh and A. Sheykhi, \textit{Modified cosmology through Kaniadakis entropy}, Mod. Phys. Lett. A {\bfseries 39}, 2450138 (2024), [arXiv:2311.01969].

\bibitem{dehyadegari2026modified} A. Dehyadegari and A. Sheykhi, \textit{Modified entropy from action principle}, Phys. Lett. B {\bfseries 880}, 140751 (2026), [arXiv:2605.29814].

\bibitem{dezhakam2026ghost} A. Dezhakam, A. Sheykhi, and A. Dehyadegari, \textit{Ghost Dark Energy in Kaniadakis Cosmology}, Nucl. Phys. B {\bf1034}, 117733 (2027), [arXiv:2607.23564].

\bibitem{altaibayeva2026} A.~Altaibayeva, U.~Ualikhanova, Z.~Umurzakhova, and
S.~Chattopadhyay, \textit{A combined Barrow entropy and QCD ghost
mechanism for late-time cosmic acceleration}, Eur. Phys. J. C
\textbf{86}, 344 (2026).

\bibitem{fractal2024} S.~Rani, N.~Azhar, and M.~M.~Alam, \textit{Cosmic analysis through
dark energy models in fractal universe with non-linear interaction
term}, Phys. Dark Univ. \textbf{46}, 101728 (2024).

\bibitem{kaniadakis2024} G. Kaniadakis, R\textit{elativistic
Roots of $\kappa$-Entropy}, Entropy {\bf26(5)}, 406 (2024).

\bibitem{abreu2016} E. M. C. Abreu, J. Ananias Neto, E. M. Barboza, and R. C. Nunes, \textit{Jeans instability criterion from the viewpoint of Kaniadakis's statistics}, Eur. Phys. Lett. {\bfseries 114}, 55001 (2016), [arXiv:1603.00296].

\bibitem{abreu2017} E. M. C. Abreu, J. Ananias Neto, E. M. Barboza, and R. C. Nunes, \textit{Tsallis and Kaniadakis statistics from the viewpoint of entropic gravity formalism}, Int. J. Mod. Phys. A {\bfseries 32}, 1750028 (2017), [arXiv:1701.06898].

\bibitem{abreu2018} E. M. C. Abreu, J. Ananias Neto, A. C. R. Mendes, and A. Bonilla, \textit{Tsallis and Kaniadakis statistics from a point of view of the holographic equipartition law}, Eur. Phys. Lett. {\bfseries 121}, 45002 (2018), [arXiv:1711.06513].

\bibitem{abreu2019} E. M. C. Abreu, J. Ananias Neto, A. C. R. Mendes, and R. M. de Paula, \textit{Loop quantum gravity Immirzi parameter and the Kaniadakis statistics}, Chaos Solitons Fractals {\bfseries 118}, 307 (2019), [arXiv:1808.01891].

\bibitem{Hay1} S. A. Hayward, \textit{Unified first law of black-hole dynamics and relativistic thermodynamics}, Class. Quant. Grav. {\bfseries 15}, 3147 (1998), [arXiv:gr-qc/9710089].

\bibitem{Hay2} S. A. Hayward, S. Mukohyama, and M. C. Ashworth, \textit{Dynamic black-hole entropy}, Phys. Lett. A {\bfseries 256}, 347 (1999), [arXiv:gr-qc/9810006].

\bibitem{Bak} D. Bak and S. J. Rey, \textit{Cosmic Holography}, Class. Quant. Grav. {\bfseries 17}, L83 (2000), [arXiv:hep-th/9902173].

\bibitem{Bertolami:2007zm}
O.~Bertolami, F.~Gil Pedro and M.~Le Delliou, Phys. Lett. B
\textbf{654}, 165 (2007) [arXiv:astro-ph/0703462 [astro-ph]].

\bibitem{Olivares:2005tb}
G.~Olivares, F.~Atrio-Barandela and D.~Pavon, Phys. Rev. D
\textbf{71}, 063523 (2005) [arXiv:astro-ph/0503242].

\bibitem{Yang2026}
W.~Yang, S.~Zhang, D.~Barbosa, M.~A.~Alvarez, S.~Pan, and
L.~Graef, \textit{Do DESI-DR2 BAO data imply a coupling of dark
matter and dark energy?}, Phys. Rev. D \textbf{114}, 063549
(2026).

\bibitem{Silva2025}
E.~Silva, M.~A.~Sabogal, M.~Scherer, R.~d.~C.~Nunes,
E.~Di~Valentino, and S.~Kumar, \textit{New constraints on
interacting dark energy from DESI DR2 BAO observations}, Phys.
Rev. D \textbf{111}, 123511 (2025).

\bibitem{Sahni:2002fz} V. Sahni, T. D. Saini, A. A. Starobinsky, and U. Alam, \textit{Statefinder: A New geometrical diagnostic of dark energy}, JETP Lett. {\bfseries 77}, 201 (2003), [arXiv:astro-ph/0201498].
\bibitem{Alam:2003sc} U. Alam, V. Sahni, T. D. Saini, and A. A. Starobinsky, \textit{Exploring the expanding Universe and dark energy using the Statefinder diagnostic}, Mon. Not. R. Astron. Soc. {\bfseries 344}, 1057 (2003), [arXiv:astro-ph/0303009].

\end{thebibliography}
\end{document}